\documentclass[12pt]{article}

\usepackage[utf8]{inputenc}
\usepackage[T1]{fontenc}
\usepackage{textcomp}
\usepackage{amsmath}
\usepackage{amssymb}
\usepackage[margin=1in]{geometry}
\usepackage{enumitem}
\usepackage{hyperref}
\usepackage{tikz}
\usetikzlibrary{positioning, shapes.geometric, arrows.meta, fit, backgrounds}
\usepackage{xcolor}
\usepackage{graphicx}
\usepackage{everypage}

\definecolor{customblue}{RGB}{26, 115, 232}
\definecolor{bgblue}{RGB}{240, 244, 255}
\definecolor{bordergray}{RGB}{180, 180, 180}

\title{An Open-Source Data Infrastructure for Alloy Synthesis Research:\\
Stage 2 --- Validated Multi-Instrument Characterization Pipelines}
\author{Iliya Radulov}
\date{October 2026}

\begin{document}

\maketitle

\begin{center}
\emph{Technical report. Sample identifiers are anonymized throughout, except where
results are validated against named public reference standards or published
literature (cited where used).}
\end{center}

\begin{abstract}
Stage 1 of this project established a structured database and desktop interface for
alloy composition design, screening, and literature cross-referencing. Stage 2 turns
that foundation into a working data layer for the laboratory's day-to-day research,
through five components of comparable weight. (i)~An \emph{element-fraction table}
converts every recorded composition into a fixed-width, one-column-per-element feature
vector for machine-learning use, and is filled automatically at sample entry, with aimed,
measured and reference compositions kept apart by an explicit type field. (ii)~A
\emph{synthesis-route log} stores the screening module's suggested alternative routes,
together with the physical reasoning behind each, as database records instead of
transient screen output. (iii)~A \emph{multi-machine architecture} moves the database
from a development container to a dedicated always-on server, verified row by row
against the source, and is accompanied by a stage-scoped repository reorganization and a
path-repair utility. (iv)~Validated \emph{characterization pipelines} for X-ray
diffraction (XRD), vibrating-sample magnetometry (VSM) and scanning electron microscopy
(SEM) share one three-layer pattern and one database schema; the XRD pipeline recovers
the certified lattice parameter of NIST SRM~660b (LaB\textsubscript{6}) to about
0.0001~\AA{}. (v)~A catalogue of \emph{engineering lessons} records the silent failure
modes found along the way. As in the Stage~1 report, the emphasis is on software
architecture, validation methodology and these lessons rather than on the underlying
materials-science results, which remain unpublished.
\end{abstract}

\section{Introduction}

Stage 1 (reported separately ~\cite{radulov2026}) addressed the front end of the research workflow:
composition entry, a multi-metric screening calculator (valence electron concentration,
atomic size mismatch, mixing enthalpy, and a melt/boil-point-based
synthesis-feasibility check), and cross-referencing against public materials databases.
That work produced a desktop application and a normalized schema, but left the
laboratory's actual measurement data --- diffraction patterns, magnetometry loops, and
micrographs --- as unstructured files on disk, parsed informally if at all.

Stage 2 closes that gap. Its scope, agreed at the outset, was threefold: (1)~build and
independently validate a correct, instrument-aware analysis pipeline for each
characterization technique in use; (2)~integrate each pipeline into the shared database
with a schema that anticipates machine-learning consumption, not just archival storage;
and (3)~make the results usable day-to-day through interactive tools, not only batch
scripts. A fourth, cross-cutting item --- restructuring the repository and the database
infrastructure to support the project's growth across multiple machines --- emerged
partway through and is reported alongside the three instrument pipelines.

Development proceeded one technique at a time rather than in parallel, with XRD first
as a deliberate ``learning integration'' (the simplest single-table case) before VSM's
more structurally complex, multi-table pipeline, and SEM last, since it carried an
unresolved GUI-toolkit question from Stage~1. This sequencing is visible in the
validation narratives below and is itself one of the project's working principles:
establish a pattern on the simplest case, then reuse it with eyes open for where it
needs to change.

\paragraph{Contributions.}
\begin{enumerate}
  \item Three independently validated, instrument-specific characterization pipelines
    (XRD, VSM, SEM), each checked against an external ground truth --- a certified
    reference standard, a published measurement protocol, or an internal cross-sample
    physical consistency check --- rather than only self-consistency.
  \item A database schema extension (nine new tables --- two for XRD and seven for VSM --- plus a composition-type field)
    designed jointly for day-to-day record-keeping and for fixed-width,
    machine-learning-ready feature extraction, populated by a consistent three-layer
    pipeline pattern (standalone analysis module, database integration module,
    interactive operator tool) reused with modifications across all three techniques.
  \item A documented, reproducible account of engineering findings across all three
    pipelines --- silent failure modes (NaN propagation, duplicate-peak fitting, a type
    mismatch at a driver boundary, a metadata field's type assumption breaking across
    formats) and one deliberate human-in-the-loop design decision (SEM phase-fraction
    judgment) adopted after automated thresholding was shown, on real data, to fail in
    sample-dependent ways --- each generalized into a lesson, in the same spirit as
    Stage~1's Section~5.
  \item A cross-cutting data layer (an auto-computed element-fraction table and an
    automatic synthesis-route recommendation log) and a migration of the project's
    infrastructure to a shared, always-on, multi-machine architecture, both reported
    here since they were built alongside the three pipelines rather than as part of
    Stage~1 or Stage~3.
\end{enumerate}

The rest of this paper is organized as follows. Section~2 positions this work relative
to existing characterization-analysis tooling and the specific published references
used for validation. Section~3 gives the shared system-level pattern reused across all
three pipelines. Sections~4--6 report each pipeline's architecture, validation, and
engineering lessons in turn. Section~7 covers the cross-cutting data and infrastructure
systems. Section~8 discusses scope and limitations, and Section~9 concludes.

\section{Related Work and Positioning}

\paragraph{Diffraction analysis.}
Full-profile refinement packages such as GSAS-II~\cite{toby2013} are the established
route to quantitative structural results, and open-source tools such as
\texttt{powerxrd} cover quick peak fitting and crystallite-size estimates. The XRD
module here has a narrower aim: reproducible single-peak parameters (position, width,
area, fit quality) from routine laboratory scans, written to a database as soon as the
file arrives. The underlying corrections are classical: the Scherrer relation for
crystallite size~\cite{scherrer1918,langford1978}, the Rachinger separation of the
K$\alpha_2$ component~\cite{rachinger1948}, and Nelson--Riley extrapolation for
lattice-parameter error~\cite{nelson1945}. The module exists because the fitting
defaults of the tool used as a cross-check (fixed fit windows, undocumented unit
conventions) were found, on real data, to produce silently wrong results near closely
spaced peaks (\S4.3). That is a finding about one tool's defaults, not a claim that no
adequate tool exists.

\paragraph{Magnetometry.}
Demagnetization effects on sheared loops are corrected here with two published cuboid
results, Aharoni's closed-form magnetometric factor for a rectangular
prism~\cite{aharoni1998} and the Prozorov--Kogan effective factor~\cite{prozorovkogan2018};
\S5.1 and \S5.2 reconcile them explicitly instead of treating them as competing claims.
The isothermal magnetic entropy change follows the discontinuous, zero-field-warm-up
protocol and Maxwell-relation formulation of Law et al.~\cite{law2018}, building on the
general magnetocaloric framework of Pecharsky and Gschneidner~\cite{pecharsky1999}.
That paper serves as the independent, citable check in \S5.2.

\paragraph{Microscopy image analysis.}
General-purpose image-analysis environments such as ImageJ~\cite{schneider2012} and
libraries such as scikit-image~\cite{vanderwalt2014} provide the building blocks used
here: Otsu thresholding~\cite{otsu1979}, Canny edge detection~\cite{canny1986} and
watershed segmentation. This work adds the instrument-specific part around them, namely
unified metadata parsing across three manufacturers' formats and a human-in-the-loop
rule for phase-fraction judgment (\S6).

\paragraph{Research-data infrastructure.}
Platforms such as NOMAD~\cite{scheidgen2023} and AiiDA~\cite{huber2020} provide
general, schema-based and provenance-tracking research-data management, and public
databases such as the Materials Project~\cite{jain2013} supply reference data
(cross-referenced in Stage~1 \cite{radulov2026}). This project occupies a different niche: a small,
laboratory-local PostgreSQL database in which each instrument's analysis is validated
against an external ground truth, and whose schema is designed jointly for lab-book use
and for fixed-width machine-learning feature extraction. We make no claim that it
replaces these platforms. It targets the layer below them, where instrument files become
trustworthy numbers.

\section{System Overview}

Each characterization technique is implemented as a three-layer stack, a pattern
established with XRD and reused, with modifications, for VSM and SEM:

\begin{enumerate}
  \item \textbf{Standalone analysis module} --- pure functions operating on parsed
    instrument data, with no database connection and no GUI dependency. Produces
    structured results (peaks, segments, features) as plain data.
  \item \textbf{Database integration module} --- transforms a standalone module's
    output into rows matching the shared schema, applies instrument-specific
    duplicate-detection rules, and writes to PostgreSQL. Kept deliberately separate
    from the analysis module itself (analysis and persistence are different
    concerns), and separate again from a thin driver-compatibility layer (\S4.3, \S5.3)
    that sanitizes NumPy scalar types before they reach \texttt{psycopg2}.
  \item \textbf{Interactive standalone tool} --- a \texttt{customtkinter} desktop
    tool, launchable directly or pre-loaded from the main application's Data Viewer,
    exposing the technique's key adjustable parameters (peak-fit sensitivity,
    branch-detection sensitivity, segmentation threshold) with a live preview and an
    explicit ``Save to DB'' action that persists only what the operator has reviewed
    and accepted.
\end{enumerate}

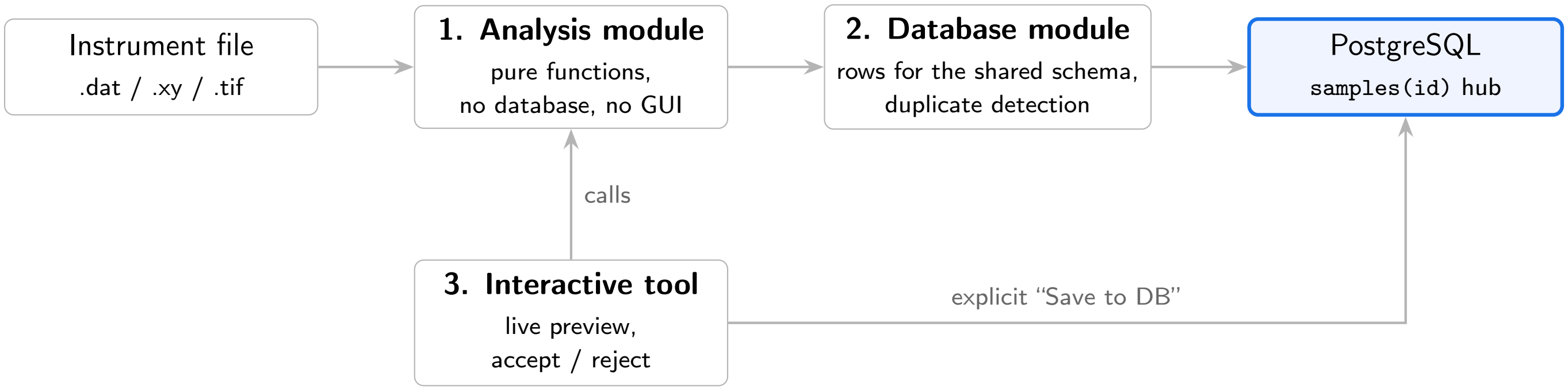
\begin{figure}[!htb]
\centering
\begin{tikzpicture}[
    node distance = 0.9cm,
    box/.style = {rectangle, rounded corners=3pt, draw=bordergray, minimum width=3.6cm,
                  minimum height=1.1cm, align=center, font=\sffamily\footnotesize},
    hub/.style = {rectangle, rounded corners=3pt, draw=customblue, fill=bgblue, line width=1.2pt,
                  minimum width=3.6cm, minimum height=1.1cm, align=center, font=\sffamily\footnotesize},
    arr/.style = {->, >=Stealth, draw=bordergray, thick},
    note/.style = {font=\sffamily\scriptsize, align=left, text=black!60}
]
\node (raw) [box] {Instrument file\\[1pt]\scriptsize .dat / .xy / .tif};
\node (mod) [box, right=1.1cm of raw] {\textbf{1. Analysis module}\\[1pt]\scriptsize pure functions,\\[-1pt]\scriptsize no database, no GUI};
\node (dbm) [box, right=1.1cm of mod] {\textbf{2. Database module}\\[1pt]\scriptsize rows for the shared schema,\\[-1pt]\scriptsize duplicate detection};
\node (pg)  [hub, right=1.1cm of dbm] {PostgreSQL\\[1pt]\scriptsize\texttt{samples(id)} hub};
\node (gui) [box, below=1.5cm of mod] {\textbf{3. Interactive tool}\\[1pt]\scriptsize live preview,\\[-1pt]\scriptsize accept / reject};

\draw [arr] (raw) -- (mod);
\draw [arr] (mod) -- (dbm);
\draw [arr] (dbm) -- (pg);
\draw [arr] (gui.north) -- (mod.south) node[midway, right, note] {calls};
\draw [arr] (gui.east) -| node[pos=0.25, above, note] {explicit ``Save to DB''} (pg.south);
\end{tikzpicture}
\caption{The three-layer pattern shared by the XRD, VSM and SEM pipelines. The analysis
module (1) is independent of the database and the interface; the database module (2)
turns its output into rows for the shared schema; the interactive tool (3) calls the
analysis module and writes to the database only when the operator saves what they have
reviewed and accepted. The tool's save step may also replace rows that the import
(1$\rightarrow$2) stored automatically.}
\label{fig:three-layer}
\end{figure}

This repeated pattern reflects a consistent design stance: fully automate what is
reliably automatable, and make the remaining judgment calls fast and visible rather
than either hiding them in a black box or leaving them as a manual offline step. The
SEM phase-fraction tool (\S6.1) is the clearest expression of this stance, but it is
present throughout --- XRD's per-peak accept/reject and VSM's per-segment accept/reject
follow the same principle.

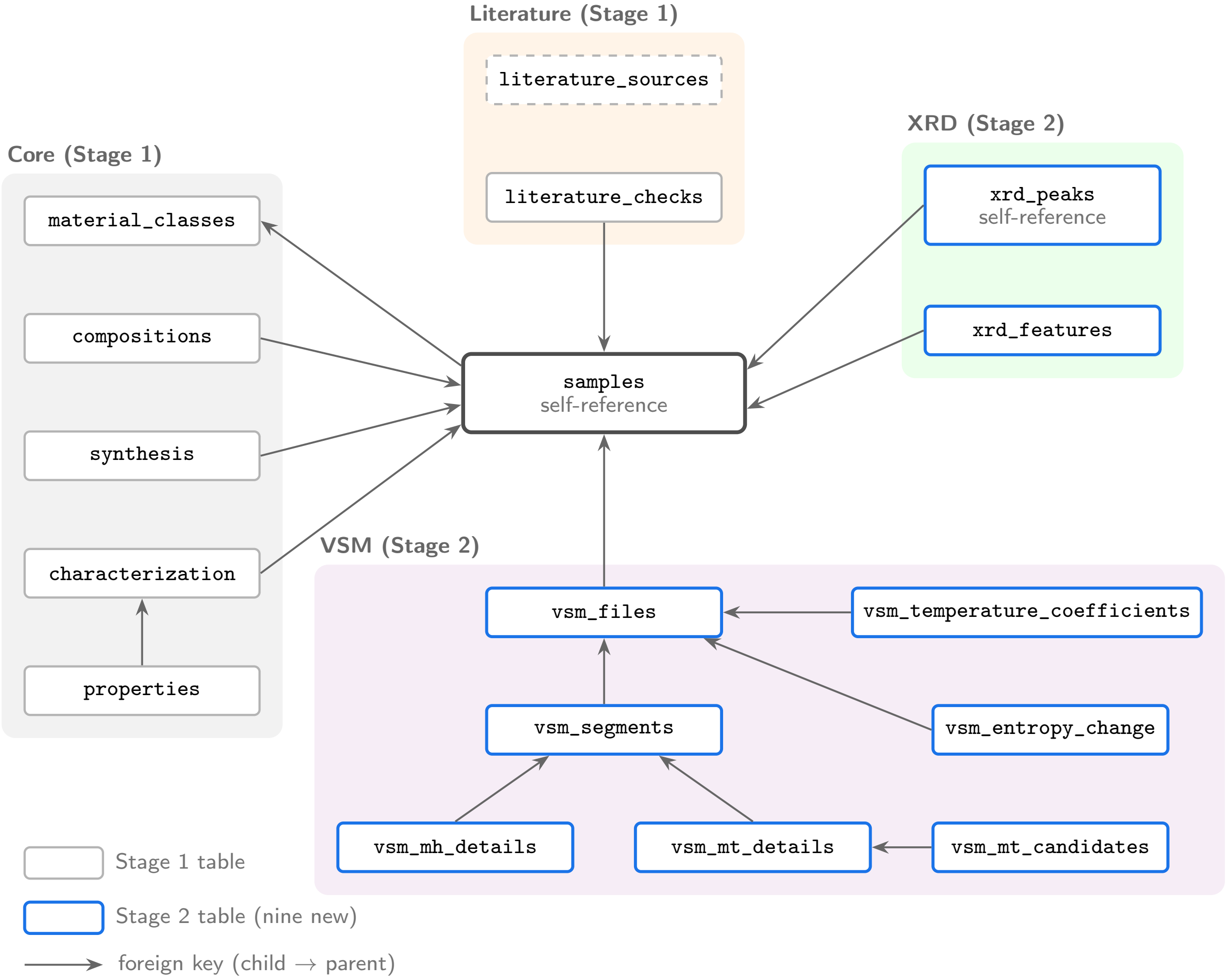
\begin{figure}[!htb]
\centering
\begin{tikzpicture}[
    t1/.style = {rectangle, rounded corners=2pt, draw=bordergray, fill=white, line width=0.8pt,
                 minimum width=3.0cm, minimum height=0.62cm, align=center, font=\ttfamily\scriptsize},
    t2/.style = {rectangle, rounded corners=2pt, draw=customblue, fill=white, line width=1.1pt,
                 minimum width=3.0cm, minimum height=0.62cm, align=center, font=\ttfamily\scriptsize},
    hub/.style = {rectangle, rounded corners=3pt, draw=black!70, fill=white, line width=1.4pt,
                  minimum width=3.6cm, minimum height=1.0cm, align=center, font=\ttfamily\scriptsize},
    sub/.style = {font=\sffamily\scriptsize, text=black!55},
    arr/.style = {->, >=Stealth, draw=black!60, line width=0.7pt},
    grp/.style = {rounded corners=5pt, inner sep=0.28cm, draw=none},
    glab/.style = {font=\sffamily\scriptsize\bfseries, text=black!60, anchor=south west, inner sep=2pt}
]
\node (samples) [hub] at (0,0) {samples\\[-1pt]{\sffamily\scriptsize\color{black!55} self-reference}};

\node (mc)   [t1] at (-5.9, 2.2)  {material\_classes};
\node (comp) [t1] at (-5.9, 0.7)  {compositions};
\node (syn)  [t1] at (-5.9,-0.8)  {synthesis};
\node (chr)  [t1] at (-5.9,-2.3)  {characterization};
\node (prop) [t1] at (-5.9,-3.8)  {properties};

\node (lc) [t1] at (0, 2.5)  {literature\_checks};
\node (ls) [t1, dashed] at (0, 4.0)  {literature\_sources};

\node (xp) [t2, minimum height=1.0cm] at (5.6, 2.4) {xrd\_peaks\\[-1pt]{\sffamily\scriptsize\color{black!55} self-reference}};
\node (xf) [t2] at (5.6, 0.8) {xrd\_features};

\node (vf)  [t2] at (0,-2.8)    {vsm\_files};
\node (vs)  [t2] at (0,-4.3)    {vsm\_segments};
\node (vmh) [t2] at (-1.9,-5.8) {vsm\_mh\_details};
\node (vmt) [t2] at ( 1.9,-5.8) {vsm\_mt\_details};
\node (vmc) [t2] at ( 5.7,-5.8) {vsm\_mt\_candidates};
\node (vtc) [t2, minimum width=4.3cm] at (5.4,-2.8) {vsm\_temperature\_coefficients};
\node (ven) [t2] at (5.7,-4.3)  {vsm\_entropy\_change};

\begin{scope}[on background layer]
  \node (gcore) [grp, fill=black!5,  fit=(mc)(comp)(syn)(chr)(prop)] {};
  \node (glit)  [grp, fill=orange!9, fit=(lc)(ls)] {};
  \node (gxrd)  [grp, fill=green!8,  fit=(xp)(xf)] {};
  \node (gvsm)  [grp, fill=violet!7, fit=(vf)(vs)(vmh)(vmt)(vmc)(vtc)(ven)] {};
\end{scope}
\node [glab] at (gcore.north west) {Core (Stage 1)};
\node [glab] at (glit.north west)  {Literature (Stage 1)};
\node [glab] at (gxrd.north west)  {XRD (Stage 2)};
\node [glab] at (gvsm.north west)  {VSM (Stage 2)};

\draw [arr] (samples.west)+(0,0.35) -- (mc.east);                       
\draw [arr] (comp.east) -- ([yshift=0.1cm]samples.west);
\draw [arr] (syn.east)  -- ([yshift=-0.15cm]samples.west);
\draw [arr] (chr.east)  -- ([yshift=-0.4cm]samples.west);
\draw [arr] (prop.north) -- (chr.south);
\draw [arr] (lc.south) -- (samples.north);
\draw [arr] (xp.west) -- ([yshift=0.3cm]samples.east);
\draw [arr] (xf.west) -- ([yshift=-0.2cm]samples.east);
\draw [arr] (vf.north) -- (samples.south);
\draw [arr] (vs.north) -- (vf.south);
\draw [arr] (vtc.west) -- (vf.east);
\draw [arr] (ven.west) -- ([xshift=-0.25cm]vf.south east);
\draw [arr] (vmh.north) -- ([xshift=-0.7cm]vs.south);
\draw [arr] (vmt.north) -- ([xshift=0.7cm]vs.south);
\draw [arr] (vmc.west) -- (vmt.east);

\node (l1) [t1, minimum width=1.0cm, minimum height=0.4cm] at (-6.9,-6.0) {};
\node [sub, anchor=west] at (l1.east) {Stage~1 table};
\node (l2) [t2, minimum width=1.0cm, minimum height=0.4cm] at (-6.9,-6.7) {};
\node [sub, anchor=west] at (l2.east) {Stage~2 table (nine new)};
\draw [arr] (-7.4,-7.3) -- (-6.4,-7.3);
\node [sub, anchor=west] at (-6.35,-7.3) {foreign key (child $\to$ parent)};
\end{tikzpicture}
\caption{The seventeen tables of the shared schema. Each arrow is a foreign key, drawn from
the referencing table to the table it references; \texttt{samples} is the hub, reached
directly or through a short chain of keys from every table that holds measurement data.
Blue-outlined tables are the nine added in Stage~2 (two for XRD, seven for VSM); the
others come from Stage~1. \texttt{samples} and \texttt{xrd\_peaks} each also reference
themselves (\texttt{parent\_sample\_id} for sample lineage, \texttt{doublet\_partner\_peak\_id}
for paired XRD peaks). \texttt{literature\_sources} has no foreign key to or from
any other table; the SEM results are stored as rows of \texttt{properties} under
\texttt{characterization}.}
\label{fig:schema}
\end{figure}

The underlying database is PostgreSQL, extended from Stage~1's \texttt{samples}-centered
schema with technique-specific tables, each linked to \texttt{samples(id)} through a
chain of foreign keys (Fig.~\ref{fig:schema}). Stage~1 provided eight tables; Stage~2
adds nine more, two for XRD and seven for VSM, for seventeen in total. Section~7 covers
the schema's cross-cutting extensions (element-fraction table, synthesis-route logging)
and the infrastructure that now serves it across three machines.

\section{XRD Pipeline}

\subsection{Architecture and Implementation}

The XRD module (\texttt{xrd\_analyzer}, developed through versions \texttt{v2}
$\rightarrow$ \texttt{v3} $\rightarrow$ \texttt{dev1}) performs background subtraction,
peak finding, and per-peak Gaussian fitting on raw two-column ($2\theta$, intensity)
pattern data. Its design evolved through several deliberate, physically motivated
stages:

\begin{itemize}
  \item \textbf{Neighbor-aware fit windowing.} Each peak's fit window and allowed
    center-shift are capped at roughly 90\% of half the distance to its nearest
    neighboring peak, rather than a fixed angular window. This replaced an earlier
    fixed $\pm1.5^\circ$ window that allowed closely spaced peaks to ``steal'' each
    other's fits, producing duplicate fitted centers (\S4.3).
  \item \textbf{Physical-unit peak separation.} The minimum-separation parameter
    passed to the peak finder is specified in degrees $2\theta$ and converted
    internally to sample count using a step size measured directly from each file's
    own data, rather than assumed constant across instruments or acquisitions.
  \item \textbf{Wavelength handling.} A six-anode lookup table (Cu, Mo, Co, Cr, Fe,
    Ag) stores both K$\alpha_1$ and K$\alpha_2$ wavelengths from user-supplied
    reference values, with K$\alpha_1$ as the default --- corrected from an earlier
    version that had used the K$\alpha_1$/K$\alpha_2$ weighted mean, a consistent
    $\sim$0.0013~\AA{} source of error given that the laboratory's instruments have no
    K$\alpha_2$-stripping monochromator. A \texttt{wavelength\_override} parameter
    additionally supports non-standard (e.g., synchrotron) sources, with an explicit
    guard preventing it from being combined with K$\alpha_2$ stripping, which is not
    physically meaningful for a monochromatic source.
  \item \textbf{K$\alpha_2$ handling.} Two complementary mechanisms: a default-on,
    whole-pattern Rachinger stripping correction (removing K$\alpha_2$'s contribution
    to peak broadening even where the doublet is not visibly resolved, which otherwise
    corrupts Scherrer crystallite-size estimates), and an optional, constrained
    two-Gaussian doublet fit for cases where K$\alpha_1$/K$\alpha_2$ are already
    visibly resolved.
  \item \textbf{Fit-quality and derived quantities.} An $R^2$ metric computed from
    each peak's own local fit residuals; Scherrer crystallite size (from the module's
    own fitted center/FWHM by default, with an optional cross-check against
    PowderXRD's own re-fit); and $d$-spacing via Bragg's law.
  \item \textbf{Optional relative-intensity filtering.} A peak-ranking filter based
    on intensity relative to the pattern's strongest peak ($I/I_{\max}$), following
    the standard ICDD convention, provided as an explicit, non-default tool rather
    than applied automatically --- it is useful for quick phase identification but
    actively discards some of the highest-precision, high-angle peaks, and is
    therefore inappropriate for precision lattice work (\S4.2).
\end{itemize}

Results are transformed into two database tables by a dedicated builder module,
deliberately separate from the analysis code itself: \texttt{xrd\_peaks}, a
long-format audit trail with one row per fitted peak (full fidelity, safe to recompute
downstream features from without re-parsing raw files), and \texttt{xrd\_features}, a
fixed-width table with one row per sample, carrying the top-five peaks by intensity as
named columns (NULL-padded where fewer peaks exist) plus sample-level aggregates. The
aggregates --- mean crystallite size and mean $R^2$ --- are computed only from peaks
meeting a quality threshold ($R^2 \geq 0.9$ by default), since on real data roughly
10--15\% of peaks that converge to a fit nonetheless do so poorly, and including them
undamped would silently degrade the sample-level statistics that a downstream model
would train on.

A separate, unvalidated utility exists alongside this pipeline for quick visual
inspection during data import --- a rough lattice-parameter read-off, not a substitute
for the fitted-peak analysis above. It was corrected during the October~2026 review:
its hand-typed reference reflection table was found to be 20--40$^\circ$ off in
$2\theta$ for every entry, and its lattice-parameter formula omitted the $l^2/c^2$ term
entirely, so every indexed reflection with a nonzero $l$ index was silently wrong. It
now computes expected reflections from the correct reference cell and its space
group's reflection conditions, matches a peak only when exactly one reflection falls
within a tight angular tolerance, and fits both lattice constants together by least
squares with reported standard errors --- validated on a synthetic pattern with known
lattice constants, recovering both to four significant figures. Because this tool's
old output was wrong by a large, obvious margin (roughly double the correct lattice
parameter), any value it produced and stored prior to this fix should be treated as
unreliable and recomputed rather than trusted.

\begin{figure}[!htb]
\centering
\includegraphics[width=0.82\textwidth]{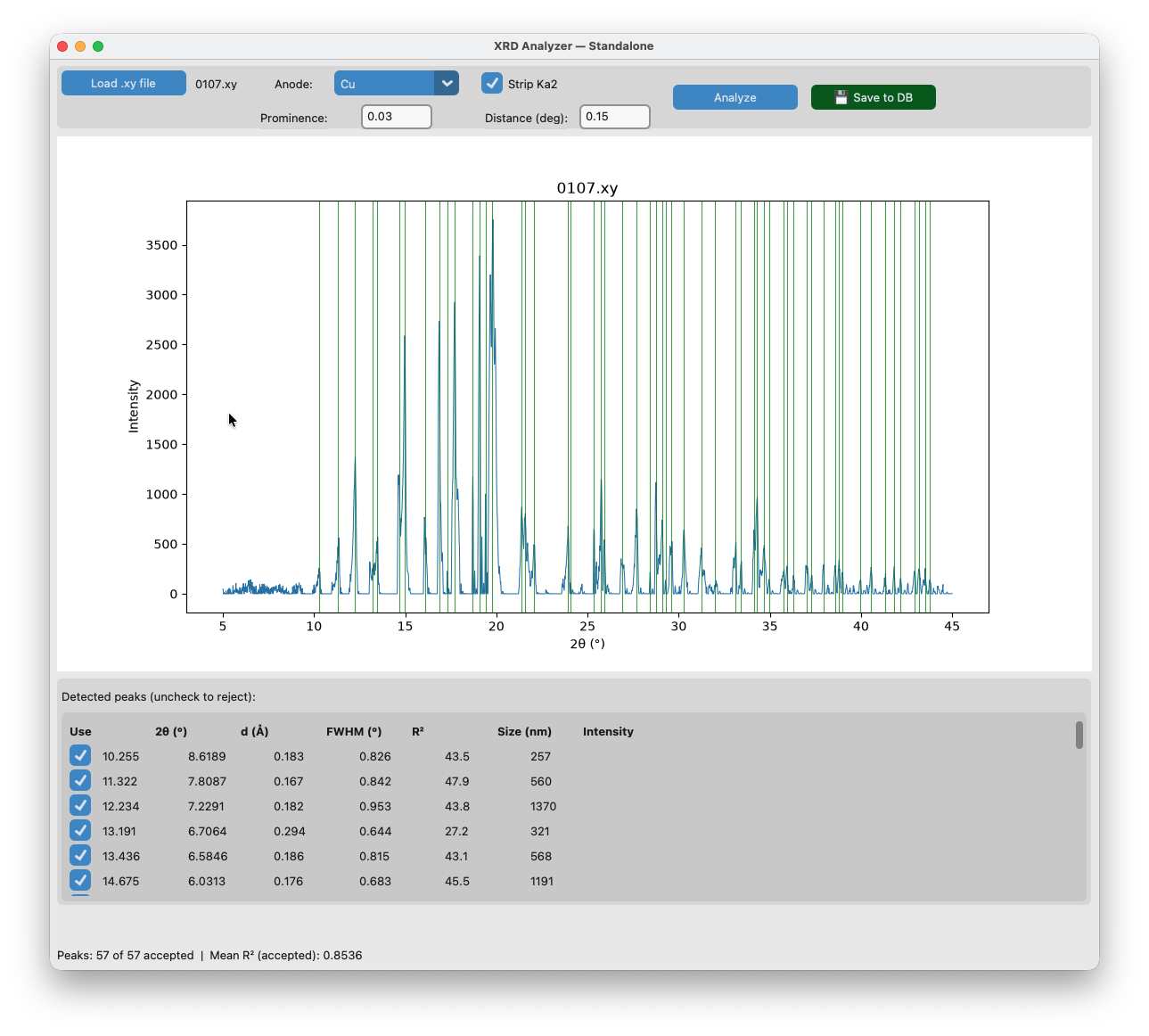}
\caption{The standalone XRD analyzer on an example pattern (Cu anode, K$\alpha_2$
stripped). Detected peaks are marked on the pattern and listed below with position,
$d$-spacing, FWHM, fit $R^2$ and crystallite size; each can be rejected individually.
The status line reports how many peaks are accepted and their mean $R^2$.}
\label{fig:xrd-tool}
\end{figure}

Figure~\ref{fig:xrd-tool} shows the interactive tool. The operator chooses the anode
and whether to strip the K$\alpha_2$ component, sets the prominence and minimum peak
distance, and reviews the fitted peaks in a table with one accept/reject checkbox per
peak; only the accepted peaks are written to the database when ``Save to DB'' is used.

\subsection{Validation}

The pipeline was validated at increasing levels of rigor. Internally, neighbor-aware
windowing was confirmed to eliminate duplicate fitted centers across multiple real
patterns (zero duplicates where the earlier fixed-window version had produced them),
and the physical-unit separation parameter was confirmed to reproduce identical peak
counts to the previous behavior at the previous default, while correctly reducing peak
count as the window was widened.

The strongest validation is external: the pipeline was run on a synchrotron
diffraction pattern of \textbf{NIST Standard Reference Material 660b
(LaB\textsubscript{6})}~\cite{nist660,black2011}, analysed with the wavelength supplied
by the beamline, $\lambda = 0.738012$~\AA{}. SRM~660b is a certified lattice-parameter
standard with large, strain-free crystallites chosen specifically to minimize real
peak broadening; its certified lattice parameter is $a = 4.15691(8)$~\AA{} at
22.5~$^\circ$C~\cite{black2011}.
Fit quality across the pattern was high ($R^2$ improving from 0.91 to 0.998 relative to
an earlier, uncorrected comparison run), and the lattice parameter computed from the
pipeline's own fitted peak positions converged, by the twelfth peak in the pattern
($2\theta \approx 35.8^\circ$), to \textbf{4.1568~\AA{}, about 0.0001~\AA{} (three
parts in $10^5$) from the certified value}. Low-angle peaks showed larger disagreement than
high-angle peaks, improving systematically with $2\theta$; this is the expected
behavior predicted by Bragg's-law error propagation (sensitivity of $d$-spacing to
angular error scales with $\cot\theta$) and is the physical basis of the established
Nelson--Riley extrapolation technique --- the pipeline's own data reproduced this
trend without being built to. One limit of this check should be stated: synchrotron
wavelengths are commonly calibrated against a reference powder, often LaB\textsubscript{6}
itself. The agreement therefore validates the pipeline's peak positions and its
$d$-spacing and lattice-parameter chain at the given wavelength; it is not an
independent test of the measurement's absolute accuracy.

\subsection{Engineering Lessons}

\textbf{Duplicate fitted peaks from fixed-window stealing.} \textbf{Defect.} A fixed
$\pm1.5^\circ$ fit window and center-shift bound allowed two real, closely spaced
peaks to converge to the same fitted center on real data, silently producing
duplicate rows with different intensities. \textbf{Fix.} Cap each peak's window and
allowed shift at a fraction of its distance to its nearest neighbor.
\textbf{Generalizable lesson.} A fit window sized for the typical case will silently
fail for the atypical one; sizing it relative to the actual local data (not a global
constant) removes the failure mode rather than merely reducing its frequency.

\textbf{A documented interface that does not match the implementation.}
\textbf{Defect.} PowderXRD's \texttt{Chart} class documents \texttt{K} and
\texttt{lambdaKa} as constructor parameters; the actual code silently ignores any such
arguments and requires them to be set as instance attributes afterward --- and
\texttt{lambdaKa} is in nanometers, not the \AA ngstr\"oms used throughout this
project's own table. \textbf{Fix.} Confirmed from source rather than docstring, and
set as attributes post-construction, with the unit conversion made explicit.
\textbf{Generalizable lesson.} A third-party library's docstring is a claim, not a
guarantee; for a value with physical consequences, verifying against the actual
executed code is worth the extra step before trusting it.

\textbf{Position matching alone is insufficient evidence of a K$\alpha_2$ doublet.}
\textbf{Defect.} An early doublet-detection criterion based solely on
predicted-vs-observed peak position produced a false positive --- a real peak pair in
test data matched position prediction to $0.1^\circ$ but had an independently fit
amplitude ratio of $\sim$1.10, nearly double the physically fixed $\sim$0.5
K$\alpha_2$/K$\alpha_1$ ratio, and more plausibly reflected genuine crystallographic
splitting. \textbf{Fix.} Added a second, independent amplitude-ratio check; both must
pass. \textbf{Generalizable lesson.} Two physically independent signals pointing the
same direction are meaningfully stronger evidence than one, especially where a single
criterion can be satisfied by an unrelated physical cause.

\textbf{Dead code surviving a partial edit.} \textbf{Defect.} An earlier edit
accidentally deleted a helper function's \texttt{def} line while leaving its body in
place; Python treats code after a \texttt{return} statement as syntactically valid but
unreachable, so the file imported and ran cleanly until the deleted function was
actually needed (Rachinger stripping), at which point it failed at runtime with no
connection to the edit that caused it. \textbf{Fix.} Root-caused via AST parsing
rather than by guessing at the call site; a full regression check across all validated
real files was re-run to confirm nothing else had silently broken.
\textbf{Generalizable lesson.} A partial edit can leave code that is syntactically
valid and behaviorally wrong in a way that only a full exercise of the affected call
chain will surface --- a pattern repeated from a different partial-deletion bug in
Stage~1 (see~\cite{radulov2026}, \S5.2).

\textbf{A driver-level type mismatch with a misleading error message.}
\textbf{Defect.} \texttt{psycopg2} has no default adapter for NumPy scalar types,
which the XRD (and, as anticipated, VSM) analysis modules produce throughout; the
resulting failure surfaced as \texttt{InvalidSchemaName: schema "np" does not exist}
--- the NumPy value's \texttt{repr()} leaking into the query, rather than any message
naming the actual type-adaptation problem. \textbf{Fix.} A small, reusable
sanitization step applied only at the database-insertion boundary, deliberately not
built into the analysis modules themselves (producing correct values and satisfying
one driver's type quirks are different responsibilities). \textbf{Generalizable
lesson.} A database driver error message can describe the symptom's shape rather than
its cause; building the fix as a boundary concern, once, meant the identical issue was
already solved when VSM reached the same integration step. (This bug also surfaces in
the Stage~1 paper's own account, \S5.3, since the failing insert there was of a
computed lattice parameter from this pipeline sharing Stage~1's persistence layer ---
the same defect, reported from each paper's own side of the boundary.)

\section{VSM Pipeline}

\subsection{Architecture and Implementation}

The VSM pipeline handles files from three instrument platforms (PPMS/DynaCool, MPMS3,
ACMS) in current laboratory use, each with a different column layout and, in two
cases, a different convention for where real moment data actually lives.
Instrument-type detection was found, on real data, to be unreliable by column count
(the same software version produced different counts across files; different versions
of the same software produced different counts for the same measurement type) --- the
pipeline instead checks for specific diagnostic column names present or absent
regardless of count (e.g., \texttt{DC Moment Fixed Ctr (emu)} for MPMS3; \texttt{M-DC
(emu)} together with \texttt{Calcoil' (emu)} for ACMS; neither, by elimination, for
PPMS/DynaCool).

The pipeline is a chain of nine composable modules, which fall into three groups.

\noindent\textbf{Preparing the file (modules 1--4).}
  \begin{enumerate}[label=\arabic*.,nosep]
    \item \emph{Type detection}, as described above.
    \item \emph{Mass extraction}: the header value is preferred, with a
      confidence-flagged filename-pattern fallback for files whose header was stripped.
    \item \emph{Segmentation} into MH (field-swept), MT (temperature-swept), idle and
      corrupted regions, using a rolling-window local range on field and temperature;
      a gap-bridging pass absorbs short idle gaps flanked by the same segment type.
    \item \emph{Self-centering quality flags}, from two signals (a blank-moment row and
      a center-position shift), since real data showed these are not fully redundant.
  \end{enumerate}

\smallskip\noindent\textbf{Extracting features (modules 5--7).}
  \begin{enumerate}[label=\arabic*.,start=5,nosep]
    \item \emph{MH features}: $H_c$ and $M_r$ from the second quadrant, i.e.\ the
      descending branch, since the practically relevant measurement is the
      demagnetization curve rather than a full closed loop. $M_r$ is read at zero
      applied field, i.e.\ it is the apparent remanence of the open sample (\S5.2).
    \item \emph{MT candidate features}: local extrema in $M$ and $dM/dT$, deliberately
      left unclassified rather than labeled as a transition type, because Curie-,
      N\'eel- and blocking-type behavior look different and the correct reading is not
      knowable in advance across the alloy systems studied here.
    \item \emph{Temperature coefficients}: $\alpha$ for $M_r$ and $\beta$ for $H_c$ (the permanent-magnet convention),
      linear in $T$ and normalized to a 293~K reference.
  \end{enumerate}

\smallskip\noindent\textbf{Deriving figures of merit (modules 8--9).}
  \begin{enumerate}[label=\arabic*.,start=8,nosep]
    \item \emph{Isothermal magnetic entropy change} $\Delta S_M$, from the Maxwell
      relation (validated in \S5.2).
    \item \emph{Demagnetizing/shearing correction} producing $BH_{\max}$ for cuboid
      samples, the standard permanent-magnet figure of merit (below).
  \end{enumerate}

\paragraph{Demagnetizing correction.}
The correction uses the laboratory's established cuboid
approximation (Prozorov--Kogan~\cite{prozorovkogan2018}),
\begin{equation}
  N^{-1} = 1 + \frac{3}{4}\frac{c}{a}\left(1 + \frac{a}{b}\right),
\end{equation}
with the field axis taken as the sample's third dimension, $c$ --- confirmed, not
assumed: $c \to 0$ recovers $N \to 1$ (thin-plate limit) and $c \to \infty$ recovers
$N \to 0$ (long-rod limit), the two physically unambiguous checks used to fix this
convention during the October~2026 pre-publication review, after an earlier internal
docstring had stated the field axis as $b$. The edge of the sample actually parallel
to the applied field must be passed as the formula's $c$ argument; \S5.2 reports an
open item regarding this formula's domain of applicability.

\paragraph{Database layer.}
A genuinely different design decision from XRD's flat row-building pattern: VSM's
foreign-key chain (file $\rightarrow$ segment $\rightarrow$ detail/candidate rows)
means child rows require a database-generated parent ID before they can be
constructed, so the VSM database-builder module is written as a single orchestration
function taking a live connection, rather than the pure, connection-free row-builder
functions used for XRD. The import stores the automatic result for every segment; it
does not compute $BH_{\max}$, which requires per-sample density and dimensions that the
import does not receive. $BH_{\max}$ is computed in the interactive VSM tool (or by
calling the pipeline with those inputs), and the tool's save step then replaces the
automatic values with the operator's reviewed ones: accepted segments carry the
re-analysed values, every other segment is stored without Hc/Mr/$BH_{\max}$ and
flagged, and the temperature coefficients are refitted from the accepted segments only.

\paragraph{Stabilization policy.}
Whether simultaneous field-and-temperature variation during a measurement transition
should be treated as a hard rejection or merely flagged was resolved as a deliberate
design choice rather than a fixed rule: real adherence to recommended stabilization
protocol varies across users and instruments, and the acceptable tolerance depends on
analysis intent (acceptable near saturation for a rough $M_s$ extraction, not
acceptable for anything precision-sensitive) --- so the segmenter reports the
condition, and whether to discard or retain-with-warning is left as a downstream,
record-creation-time decision.

\begin{figure}[!htb]
\centering
\includegraphics[width=0.82\textwidth]{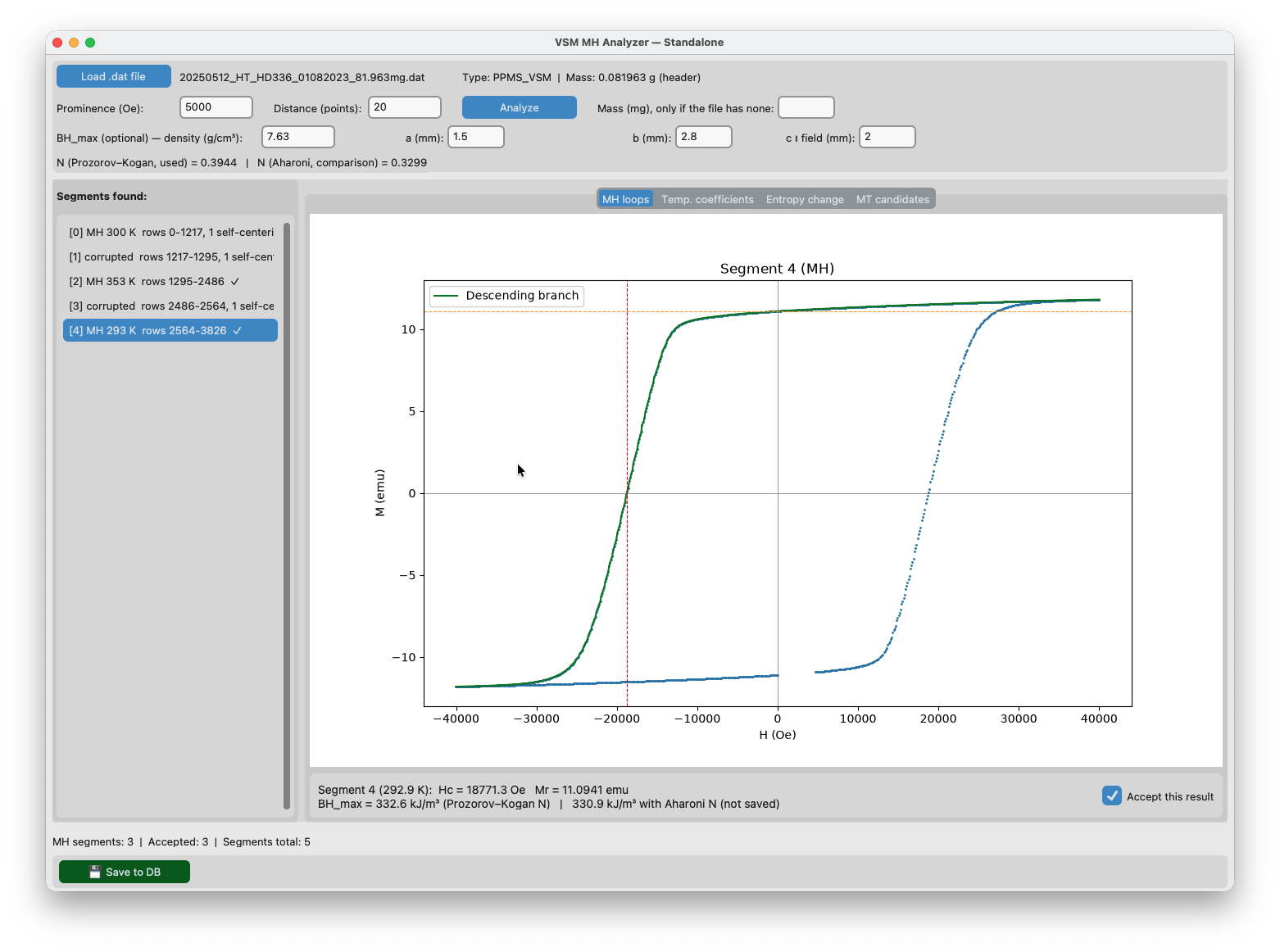}
\caption{The standalone VSM analyzer, MH tab, on sample HD336 (hot-deformed at
825~$^\circ$C), 293~K segment. The detected segment is plotted with its descending
branch highlighted and the coercivity crossing marked. With density
(7.63~g/cm$^3$) and cuboid dimensions ($1.5 \times 2.8 \times 2$~mm, the 2~mm edge
along the field) entered, $BH_{\max}$ is computed with the Prozorov--Kogan factor
(332.6~kJ/m$^3$) and the Aharoni value is shown for comparison (330.9~kJ/m$^3$).}
\label{fig:vsm-tool}
\end{figure}

Figure~\ref{fig:vsm-tool} shows the MH tab of the interactive tool. Segmentation
parameters, the sample mass (read from the file or filename, or entered when absent) and
the optional density and cuboid dimensions for the $BH_{\max}$ calculation are set at
the top; each detected segment is listed on the left and can be accepted or rejected,
with its coercivity and remanence shown below the plot. When density and dimensions are
entered, $BH_{\max}$ is also computed and both demagnetizing factors are displayed, the
Prozorov--Kogan value that is used and the Aharoni value for comparison, which is not
saved, as in the figure; without them, $BH_{\max}$ is simply not computed. The remaining tabs
cover temperature coefficients, entropy change and the MT candidates.

\subsection{Validation}

Validation proceeded at three levels, from a physical consistency check, to a
reimplemented calculation checked against a published protocol, to a derived
mathematical result.

\paragraph{Level 1: cross-sample agreement.}
Independently measured, independently processed real samples produced nearly
identical temperature coefficients ($\beta(H_c)$ of $-0.607$\%/K and $-0.611$\%/K,
$R^2 = 0.996$ and $0.9999$; $\alpha(M_r)$ of $-0.123$\%/K and $-0.110$\%/K, $R^2 =
0.997$ and $0.9995$) --- a genuine cross-validation against real physics rather than
mere internal self-consistency, and incidentally a validation of the standard
linear-in-$T$ assumption over the measured range rather than an assumption adopted
without checking.

\paragraph{Level 2: entropy change against a published protocol.}
The isothermal magnetic entropy change module was checked against real, previously
trusted output from an earlier (now inaccessible) implementation, agreeing to within
1\% at nearly every temperature point across two independent target field changes,
using the real sample mass found in a header the user had forgotten still existed ---
a mass that itself matched the value back-calculated from the validation to within
0.3\%, before the header value was located. The measurement protocol and
Maxwell-relation formulation follow Law et al.~\cite{law2018}, confirming both the
discontinuous, isothermal, zero-field-warm-up protocol and the decision to use only
the up-sweep branch of each isotherm, appropriate given this material's genuine
magnetic hysteresis.

\paragraph{Level 3: shearing correction and $BH_{\max}$.}
This level rests on a synthetic ground truth rather than on measured data. A synthetic
test of the demagnetizing (shearing) correction recovered a known intrinsic $H_c$ to
within $\sim10^{-13}$~Oe, confirming that the correction is numerically exact. The
correction, $H_{\mathrm{int}} = H_{\mathrm{applied}} - NM$ in SI units, moves every
point of the loop along the field axis by an amount proportional to that point's own
magnetization. It therefore leaves $H_c$ exactly unchanged, because $M = 0$ at the
coercivity crossing. It does change the remanence. $M_r$ is defined at zero
\emph{internal} field, which on the measured loop lies at $H_{\mathrm{applied}} = N M_r
> 0$, not at zero applied field. The value read at $H_{\mathrm{applied}} = 0$, which
is what the pipeline stores, is the apparent remanence of the open sample; it is lower
than the intrinsic value by a fraction of about $\chi N / (1 + \chi N)$, where $\chi$
is the reversible (recoil) susceptibility near remanence. For HD336 ($N = 0.394$),
the intrinsic remanence, read on the measured descending branch at
$H_{\mathrm{applied}} = 5181$~Oe, is 11.230~emu against the stored 11.094~emu: 1.2\%
higher ($J_r = 1.314$~T instead of 1.298~T), corresponding to $\chi \approx 0.03$.
\S5.3 records how this effect was first missed. $BH_{\max}$
is computed from the fully corrected curve, and it is the quantity most strongly
affected by shearing (a maximum of the product $B \times H$ over the whole second
quadrant, not a single crossing); it was therefore the main validation target.
The resulting $BH_{\max}$ value, computed for a real hot-deformed sample (HD336, hot-deformed at
825~$^\circ$C, measured at 293~K,
density 7.63~g/cm$^3$), was 332.6~kJ/m$^3$ --- within the range expected for a
good sintered or hot-deformed NdFeB-grade magnet (commercial grades typically
$\sim$320--430~kJ/m$^3$).

The same pipeline's $H_c$ and $M_r$ were also compared with an internal, unpublished
reference table. Both measured $H_c$ values (converted to kA/m) fell inside the
table's corresponding ranges. $M_r$, after density correction with the density of
7.61~g/cm$^3$ specified for the commercial starting powder of these samples, came out
roughly 4--7\% \emph{below} the table. (HD336, made from recycled powder whose heavy
rare earths and cobalt raise the density, has 7.63~g/cm$^3$.) Part of
this gap is expected from Level~3 above: the stored $M_r$ is the apparent remanence
of the open sample in the VSM, whereas the reference values were measured in closed
circuit with a hysteresisgraph, where the sample sits between the pole pieces and
shows no demagnetizing field. For HD336 this correction is 1.2\%; for samples of
similar shape it would account for about one percentage point of the gap. The
remainder is plausibly because the measured
specimens are not guaranteed to be the exact ones behind the table row, rather than a
pipeline error, but this has not been independently confirmed. It is consistent in
sign with a $BH_{\max}$ at the lower end of the expected range.

The correction was also reconciled with the laboratory's own spreadsheet practice. That
practice performs the demagnetization subtraction in SI-consistent kA/m for both $H$
and $M$, where the standard relation carries no $4\pi$, whereas the independently
derived CGS form ($H_i = H_{\mathrm{applied}} - 4\pi N M$) does; the $4\pi$ in the
laboratory's chain appears instead in the Oe-to-kA/m field conversion and in the
polarisation conversion. The two are therefore the same physics in different unit
conventions, not competing results. The demagnetizing-factor and polarisation
formulas reproduced two worked examples from the laboratory's own materials.

\paragraph{Sample geometry and axis assignment.}
The demagnetizing factor depends strongly on which sample edge lies along the field.
For the sample behind the 332.6~kJ/m$^3$ figure (HD336, a $1.5 \times 2.8 \times
2$~mm piece), taking the 2~mm edge as the field axis gives $N = 0.394$, whereas taking
the 1.5~mm edge gives $N = 0.509$ and the 2.8~mm edge gives $N = 0.290$. This spread
would have produced a confidently wrong $BH_{\max}$ if the assignment had been guessed. Since
$\frac{c}{a}\left(1 + \frac{a}{b}\right) = \frac{c}{a} + \frac{c}{b}$, the formula is
symmetric in the two edges perpendicular to the field, and only the choice of the
field edge matters. For this sample the 2~mm edge is the thickness of the pressed disc and was taken as
the field axis, giving $N = 0.3944$; the two in-plane edges (1.5 and 2.8~mm) are
interchangeable in the formula; this value is unchanged by the October~2026 docstring correction, which
concerned the documentation of the convention rather than this number.

\paragraph{Open caveats on $BH_{\max}$.}
Two caveats remain open. First, the Prozorov--Kogan formula is strictly derived for
diamagnetic ($\chi = -1$) samples. It was adopted because it reproduces the
laboratory's established practice exactly, not because it was shown to be the more
accurate choice for a ferromagnet. For this sample's geometry the more general Aharoni
magnetometric factor~\cite{aharoni1998} (implemented alongside, \S5.1) gives a
materially different value (0.330 versus 0.394). The resulting $BH_{\max}$, however, differs by less than one
percent (330.9 versus 332.6~kJ/m$^3$ for the same loop, both from the interactive tool).
Second, the field-axis assignment has been checked only for the sample above; it has
not been re-confirmed against the corrected convention for every other sample the
pipeline has processed. Neither
caveat changes the pipeline's internal correctness, since the numerical exactness
check holds for either factor, but the first bears on whether 332.6~kJ/m$^3$ is the
right number and the second on whether other stored $BH_{\max}$ values are. Both are
carried into \S8. The final conversion step ($B \times H$ to kJ/m$^3$) was also
derived from the exact SI identity ($\mathrm{T}\cdot\mathrm{A/m} = \mathrm{J/m}^3$)
rather than by replicating the spreadsheet's own conversion step, and a direct
cross-check against a trusted $BH_{\max}$ reference number from the laboratory's own
workflow remains outstanding (\S8).

\subsection{Engineering Lessons}

\textbf{NaN propagation silently masking real physical variability.}
\textbf{Defect.} The segmenter's rolling-window range calculation used plain
\texttt{max()}/\texttt{min()}, which propagate NaN across an entire window if even one
blank value (e.g., an initial instrument settling row) falls inside it; since
\texttt{NaN > threshold} silently evaluates to \texttt{False} rather than raising,
this masked a genuine $\sim$60~K temperature jump between isotherms, merging three
physically distinct MH loops into one segment. \textbf{Fix.} NaN-aware
(\texttt{nanmax}/\texttt{nanmin}) range calculation, confirmed via full regression to
change nothing on the files that happened not to have a NaN landing at a critical
transition. \textbf{Generalizable lesson.} A NaN-tolerant comparison does not fail
loudly --- it fails by quietly answering ``no'' to a question it was never actually
able to evaluate, which is a more dangerous failure mode than a crash.

\textbf{A real decimal point defeating a filename-parsing pattern.} \textbf{Defect.}
The mass extractor's filename fallback handled plain integers and
underscore-as-decimal conventions, but a genuine decimal point in a real filename
(e.g., an \texttt{85.304mg} pattern) fell through to the loosest matching pattern,
which silently captured only the digits after the period, returning a mass roughly
280 times too small. \textbf{Fix.} A new, higher-priority pattern for literal decimal
points, checked before the looser fallback, with full regression confirmed against
every previously validated filename. \textbf{Generalizable lesson.} A fallback
pattern ordered from strict to loose is only as safe as its coverage of real, observed
formats --- a new real file is often the actual test of an assumption that synthetic
or historical test cases never exercised.

\textbf{A structural import assumption invisible until deployed in the real
directory layout.} \textbf{Defect.} Two modules used bare sibling imports that
resolve correctly only when Python's module search path happens to include the
importing file's own directory --- true in every prior sandbox test (always run from
the same folder as the target file) but false in the real application, where the
integration module imports these from a different directory than the modules
themselves live in. \textbf{Fix.} Explicit \texttt{sys.path} insertion of each
module's own directory at import time, verified by reproducing the exact real error in
isolation, confirming a negative control still reproduced it with the fix removed, and
then confirming the fix resolved it --- not simply patched and assumed.
\textbf{Generalizable lesson.} An import pattern that works in every test environment
can still depend on an accident of how that environment happens to be invoked; the
real deployment layout is the only test that actually exercises the assumption.

\textbf{A symmetry argument that held for one crossing and not the other.}
\textbf{Defect.} The shearing module's documentation stated that the correction leaves
both $H_c$ and $M_r$ unchanged, because the correction term is proportional to $M$,
``which vanishes at both crossings''. $M$ vanishes at the $H_c$ crossing only; at the
remanence crossing it is the field that is zero, and after the correction the point of
zero internal field is a different point of the loop. The synthetic test confirmed the
$H_c$ half of the claim, and the $M_r$ half was never tested on its own, so stored
$M_r$ values are apparent rather than intrinsic remanence (\S5.2). \textbf{Fix.} Found
during the final review of this report; the stored values are now described as
apparent remanence, and computing the intrinsic remanence is listed as an open item
(\S8). \textbf{Generalizable lesson.} A test confirms only what it actually compares.
When a correction moves the points of a curve, a quantity defined by a condition on the
curve must be found again by applying that condition after the correction --- and each
claimed invariance needs its own check, even when one argument seems to cover several.

\textbf{Filename conventions.} When the sample mass is not stored in the file header,
it is read from the filename. The parser accepts the conventions found in our own data
and in a test batch from another operator: a value followed by \texttt{mg}, with an
underscore, point or comma as the decimal separator and an optional leading \texttt{m}, in
upper or lower case. That test batch exposed a real defect: names with a point or comma
decimal (for example \texttt{95.98mg}) were read silently as only the digits after the
separator (98~mg), with errors of up to a factor of seventy. This is now fixed and covered
by a test. Arbitrary naming cannot be anticipated, so we recommend a consistent, simple
scheme (one decimal separator, one unit, one file extension); where the mass cannot be
read, the parser reports none and the interactive tool accepts it as a manual entry.

\section{SEM Pipeline}

\subsection{Architecture and Implementation}

Early in Stage~2, ``SEM characterization'' was recognized to conflate two genuinely
different tasks: low-magnification phase, particle, and pore quality control ---
general, applicable to essentially every sample shortly after synthesis --- and
high-resolution grain-alignment and texture analysis, meaningful only for samples that
have already undergone a specific process such as hot deformation, and closer in
character to dedicated research on that process than to general Stage~2
characterization. This project explicitly scoped itself to the former for Stage~2,
deferring the latter.

Three manufacturers' instruments are in routine use, each with an incompatible
metadata convention, unified under one parser with per-format auto-detection:

\begin{itemize}
  \item \textbf{Zeiss}: metadata is embedded in proprietary compressed binary TIFF
    tags (34118/34119) --- the mechanism originally diagnosed during this project's
    earlier characterization work, predating the three-layer pipeline pattern used
    elsewhere in this paper and out of the Stage~1 paper's own scope (its Section~3
    explicitly excludes raw-file quantitative extraction). A further real bug was
    found and fixed here: extracted values arrive as unit-embedded strings (e.g.,
    \texttt{"25.00 K X"}, \texttt{"11.09 nm"}), which a na\"ive \texttt{float()}
    conversion silently fails on; proper regex-based extraction, including correct
    interpretation of the \texttt{K} magnification suffix, was cross-checked exactly
    against a historically validated pixel-size value.
  \item \textbf{JEOL}: the TIFF file itself carries no usable calibration metadata
    (confirmed directly --- only generic tags, and the apparent resolution field is a
    print-DPI setting, not a real calibration value). Real metadata lives in a
    sidecar \texttt{.txt} file in a simple \texttt{\$KEY value} format, directly
    providing magnification, accelerating voltage, working distance, signal mode, and
    --- critically --- a scale-bar length in both pixels and physical units for
    direct calibration.
  \item \textbf{Tescan}: a sidecar \texttt{.hdr} file in standard INI format, parsed
    with Python's built-in \texttt{configparser}, giving pixel size directly in
    meters with no conversion required. Tescan image data is natively 16-bit, unlike
    the 8-bit data from the other two instruments, which required a corresponding
    adaptation in the grain-detection module (\S6.3).
  \item Files missing their required sidecar are handled by returning an explicit
    \texttt{format='unknown'} rather than a guessed result.
\end{itemize}

Grain detection uses watershed segmentation (Canny edge detection $\rightarrow$
dilation $\rightarrow$ distance transform $\rightarrow$ connected-component labeling
$\rightarrow$ watershed), extracted from an earlier exploratory interactive tool and
validated as a standalone module with the analysis math unchanged. Two further
refinements were required before it worked reliably on real data: automatic detection
and cropping of each image's databar footer (via a row-brightness-drop heuristic,
robust to varying image sizes rather than a hardcoded row range), and adaptive,
per-image Canny thresholds computed from each image's own gradient-magnitude
percentiles, replacing fixed thresholds that failed outright on the majority of real,
genuinely low-contrast images (\S6.3).

Phase-fraction analysis is deliberately not fully automated. Automatic (Otsu)
thresholding was tested against real images from all three formats and found to fail
in two materially different, sample-dependent ways (\S6.3), leading to an explicit
design decision: automate what is reliably automatable --- file loading, pixel
calibration, footer cropping --- and keep the actual phase-boundary judgment with a
human operator, via an interactive tool offering Otsu's result as a starting
suggestion with a live threshold slider. The resulting operator-confirmed fraction and
threshold are the only values ever persisted; nothing from automatic thresholding is
saved without explicit confirmation.

\begin{figure}[!htb]
\centering
\includegraphics[width=\textwidth]{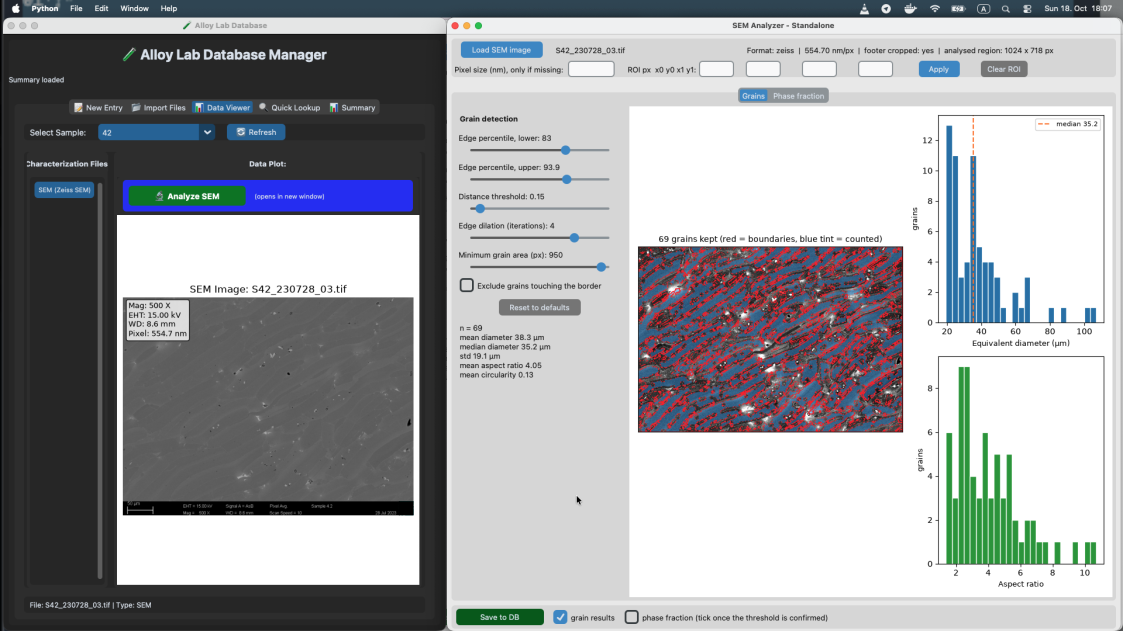}
\caption{The SEM analyzer opened from the Data Viewer. Left: the main application showing
the selected micrograph with the metadata read from the file (magnification, accelerating
voltage, working distance, pixel size). Right: the standalone analyzer, grain tab, with
the operator-chosen settings for this image (edge percentiles 83 and 93.9, distance
threshold 0.15, dilation 4, minimum area 950 px, border grains not excluded). Red lines
mark detected boundaries and the blue tint the grains that are counted; the histograms
show equivalent diameter and aspect ratio.}
\label{fig:sem-tool}
\end{figure}

Figure~\ref{fig:sem-tool} shows the interactive tool, opened from the main application's
Data Viewer (left), which displays the selected micrograph with the metadata read from
its file. In the grain tab (right), the edge percentiles, distance threshold, edge
dilation and minimum grain area are adjusted with sliders, and the overlay, the grain
count and the size and shape histograms update live; a second tab provides the
threshold-based phase fraction. The tool reads the pixel calibration and footer crop from
the file's own metadata, and its results are saved only on request, together with the
parameters that produced them.

\subsection{Validation}

The grain-detection module was validated against sixteen real images of deliberately
mixed quality. With fixed Canny thresholds, nine of twelve test images failed
outright, each returning a single ``grain'' that was in fact the entire cropped frame
(confirmed quantitatively: edge-pixel coverage near zero, reported grain area matching
the full frame area). Adaptive, per-image thresholding resolved seven of these nine;
the remaining two were confirmed to be images the operator had deliberately selected
as lower-quality test cases, and the tool's correct behavior was to flag them as
unreliable rather than force a confident answer --- a result treated as a successful
validation outcome, not a remaining defect. A further, physically grounded limit was
identified directly rather than chased with more threshold tuning: on fresh fracture
surfaces, the tool was found to be tracing a compositional intergranular phase rather
than actual grain boundaries, because a fracture surface presents three-dimensional
topographic facets that the algorithm's two-dimensional compositional-contrast
assumption cannot resolve --- correctly diagnosed as requiring a different technique
(e.g., EBSD) rather than further algorithmic adjustment.

The phase-fraction tool's internal logic was validated by construction rather than
against an external standard: threshold changes were confirmed to produce monotonic
phase-fraction and area changes (stricter threshold $\rightarrow$ lower fraction),
inverting the phase selection produced an exact complement (13.91\% + 86.09\% =
100.00\% on one real test image), and the calibrated area readout matched a manual
hand calculation exactly for a known pixel count and calibration value. The underlying
design decision not to fully automate threshold selection was itself validated by a
real, cross-technique finding: an apparent segmentation failure on a Tescan image,
initially suspected to be a directional surface-texture artifact confusing the
algorithm, was confirmed instead to be genuine physical structure via a Kerr
microscopy image of the same feature class (Kerr microscopy specifically images
magnetic domain contrast, not topography or composition) --- the simple thresholding
approach was not wrong, it was correctly detecting real contrast arising from a
physical source other than the one intended for this particular measurement.

\subsection{Engineering Lessons}

\textbf{A fixed detection threshold failing on the majority of real images.}
\textbf{Defect.} Fixed Canny edge-detection thresholds, adequate on the images used
during initial tool development, failed outright on nine of twelve independently
selected real test images, each genuinely low-contrast (gradient magnitude maxing
around 100--120, well below the fixed threshold of 150). \textbf{Fix.} Per-image
adaptive thresholds computed from each image's own gradient-magnitude distribution.
\textbf{Generalizable lesson.} A threshold tuned against a small, self-selected set of
development images is a statement about that set's contrast characteristics, not a
general property of the instrument or the technique; real image diversity is the
actual specification.

\textbf{Automatic segmentation correctly detecting the wrong physical signal.}
\textbf{Defect/non-defect.} Automatic (Otsu) phase thresholding appeared to fail on a
real Tescan image, attributed initially to directional surface texture confusing the
algorithm. \textbf{Investigation.} A Kerr microscopy image of the same feature class
confirmed the ``texture'' was real physical structure, not an artifact --- the
algorithm was detecting genuine contrast, just not the contrast intended for this
analysis. \textbf{Resulting decision.} Rather than attempt to engineer around sample-
and technique-dependent failure modes that are not really algorithmic errors, keep
phase-boundary judgment with the operator and automate only the genuinely reliable
preprocessing steps. \textbf{Generalizable lesson.} A segmentation ``failure'' is not
always a bug to fix --- sometimes it is correct detection of the wrong thing for the
purpose at hand, and the right fix is a change in where human judgment sits in the
pipeline, not a better threshold.

\textbf{A metadata field silently returning the wrong type across formats.}
\textbf{Defect.} The grain-analyzer's internal metadata parser was written against
Zeiss's string-with-units convention (\texttt{"11.09 nm"}); the unified metadata
module instead returns Tescan's pixel size as a plain float, and the Zeiss-oriented
regex match silently failed against it, leaving Tescan grain-size measurements
uncalibrated with no error raised. \textbf{Fix.} An explicit type check branching on
string-vs-numeric input before parsing. \textbf{Generalizable lesson.} Unifying
several formats behind one interface removes the need for calling code to know which
format it received --- but only if every downstream consumer is updated to the
unified interface's actual output types, not just its field names.

\textbf{Scope and limitations.} The SEM analyzer is intended as a first-pass tool: it
gives a quick, quantitative impression of the microstructure (approximate grain count,
size and shape, and a threshold-based phase fraction) before any dedicated analysis. It is
not meant to replace the specialised microscopy-analysis software and instrument-specific
tools that the community already maintains, and for precise or publication-grade
quantification we recommend those tools. Grain detection is semi-automatic: the
edge-percentile, distance-threshold, dilation and minimum-area settings are chosen by the
operator and are stored with every saved result, so each value can be traced back to the
settings that produced it. Results depend on image contrast and resolution; grains smaller
than roughly ten pixels across are not resolved reliably, which, for example, limits the
analysis of nanoscale grains at lower magnification. Values should therefore be compared
between samples only when acquired and analysed under identical conditions.

\section{Cross-Cutting Systems}

\subsection{Element-Fraction Table}

Stage~1's \texttt{compositions} table already stored composition data in long format
(one row per sample--element pair, with weight-percent and an unpopulated
atomic-percent column). A backfill script computed atomic percent from weight percent
for existing samples using standard atomic weights spanning the full periodic table
(not limited to elements currently in use, so it would not require extension as new
elements appear in future samples), validated by confirming every sample's atomic
percentages summed to exactly 100.000\% and that the resulting compositions were
physically sensible for the alloy systems in question.

A wide-format reshaping function --- deliberately not a new physical database table,
which would require a schema migration each time a new element appeared in any future
sample and would otherwise be mostly empty cells per row --- pivots the long-format
data into one row per sample and one column per element, zero-filling elements a
given sample does not contain (a real zero, not a missing value), for direct
consumption by downstream Python/ML tooling, with CSV export as a simple,
language-agnostic handoff format.

This was later wired automatically into new-sample entry: a dedicated database method
accepts the already-computed element components directly from the existing mass
calculator (which already computes both weight and atomic percent per element) and
writes them with an explicit \texttt{composition\_type} field distinguishing aimed
(nominal/target), measured (from instrumental analysis), and reference (literature)
composition records --- added as a schema extension (\texttt{CHECK} constraint on an
enumerated text column) rather than a new table, preserving the single long-format
source of truth.

Automatic entry covers only compositions that pass through the mass calculator. For
compositions known by other means --- a measured composition from instrumental
analysis, or a literature reference --- the layer is completed by an
interactive standalone tool of the same kind as for the other techniques (\S3). The operator types
element and value rows (or pastes them, e.g.\ ``Nd 26.7, Fe 72.3, B 1.0'') in either
weight or atomic percent and presses Evaluate. The tool returns both percentages, the
wide-format row, and validation messages: unknown or duplicate elements and
non-positive values are errors rather than being skipped, since dropping an element
would silently change every other element's normalization, and a sum that is not
about 100 is flagged. Nothing is written without an explicit save under a chosen
\texttt{composition\_type}, replacing existing rows of that type only after
confirmation, in a single transaction. The calculation core is a set of pure functions
checked against a hand calculation for Nd$_2$Fe$_{14}$B (26.68, 72.32 and 1.00~wt\%)
and an exact weight--atomic round trip.

\subsection{Synthesis-Route Auto-Save}

The Stage-1 screening module already computed a synthesis-feasibility assessment and,
where the target composition appeared difficult to produce by open melting, a list of
suggested alternative routes (e.g., mechanical alloying, powder sintering, diffusion
bonding) --- displayed to the operator but never persisted. An auto-save step,
triggered immediately after a new sample's composition is recorded, extracts this
assessment and writes each suggested route as its own record in the existing
(previously unused) synthesis table, with the full physical reasoning preserved in a
notes field, so a route choice made months earlier remains self-explanatory without
requiring the original screening session to be reconstructed. A first implementation
attempt failed silently because the suggested-routes list is nested one level deeper
in the screening result than the auto-save code assumed; corrected once traced to the
actual result structure.

\subsection{Infrastructure and Multi-Machine Architecture}

The repository was reorganized into stage-scoped packages (\texttt{stage\_one/},
\texttt{stage\_two/}, \texttt{stage\_three/} as a placeholder) with several explicit,
discussed decisions: the Stage~1 schema-creation SQL remains a frozen, shared
foundation, while the live database instance itself is treated as belonging to
Stage~2 going forward, since every table added since Stage~1 already references the
same \texttt{samples} table; shared credentials and configuration remain at the true
repository root rather than duplicated per stage, since secrets are a different
category from stable stage-specific logic; and the proven, working application entry
point remains at the root rather than being moved for the sake of directory tidiness
alone. During execution, a bulk cleanup operation was found, via routine \texttt{git
status} inspection before committing, to have affected a far larger set of files than
intended --- traced to an earlier ``archive copy'' that had actually been a move,
leaving some files existing only in an external backup location rather than in both
places as assumed. Because nothing had yet been committed, full recovery was possible
via a straightforward restore, and the practice of checking the actual scope of a bulk
change before committing was adopted explicitly going forward.

\begin{figure}[!htb]
\centering
\begin{tikzpicture}[
    box/.style = {rectangle, rounded corners=3pt, draw=bordergray, minimum width=3.6cm,
                  minimum height=1.3cm, align=center, font=\sffamily\footnotesize},
    hub/.style = {rectangle, rounded corners=3pt, draw=customblue, fill=bgblue, line width=1.2pt,
                  minimum width=4.2cm, minimum height=1.5cm, align=center, font=\sffamily\footnotesize},
    old/.style = {rectangle, rounded corners=3pt, draw=bordergray, dashed, minimum width=3.6cm,
                  minimum height=1.3cm, align=center, font=\sffamily\footnotesize, text=black!60},
    arr/.style = {->, >=Stealth, draw=bordergray, thick},
    mig/.style = {->, >=Stealth, draw=customblue, very thick},
    note/.style = {font=\sffamily\scriptsize, align=center, text=black!60}
]
\node (old) [old] {Development machine\\[1pt]\scriptsize local Docker container\\[-1pt]\scriptsize (decommissioned)};
\node (srv) [hub, right=3.6cm of old] {\textbf{Always-on server}\\[1pt]\scriptsize canonical PostgreSQL database};
\node (work) [box, above right=1.6cm and 0.6cm of srv, anchor=south west] {\textbf{Primary working machine}\\[1pt]\scriptsize application, analysis tools};
\node (gpu) [box, below right=1.6cm and 0.6cm of srv, anchor=north west] {\textbf{GPU-equipped machine}\\[1pt]\scriptsize local model computation\\[-1pt]\scriptsize (Stage 3 onward)};

\draw [mig] (old) -- node[above, note] {\texttt{pg\_dump}} node[below, note] {\texttt{scp}, \texttt{pg\_restore}} (srv);
\draw [arr, <->] (work.south west) -- ++(-0.5,0) |- (srv.north east) node[pos=0.25, right, note] {read / write};
\draw [arr, <->] (gpu.north west) -- ++(-0.5,0) |- (srv.south east) node[pos=0.25, right, note] {read / write};
\end{tikzpicture}
\caption{Multi-machine architecture after the database migration. The database moved
from a local container on the development machine to a dedicated, always-on server
(\texttt{pg\_dump}, \texttt{scp}, \texttt{pg\_restore}), verified row by row against
the source; the server is now the single canonical database for the working machine
and the GPU-equipped machine.}
\label{fig:infrastructure}
\end{figure}
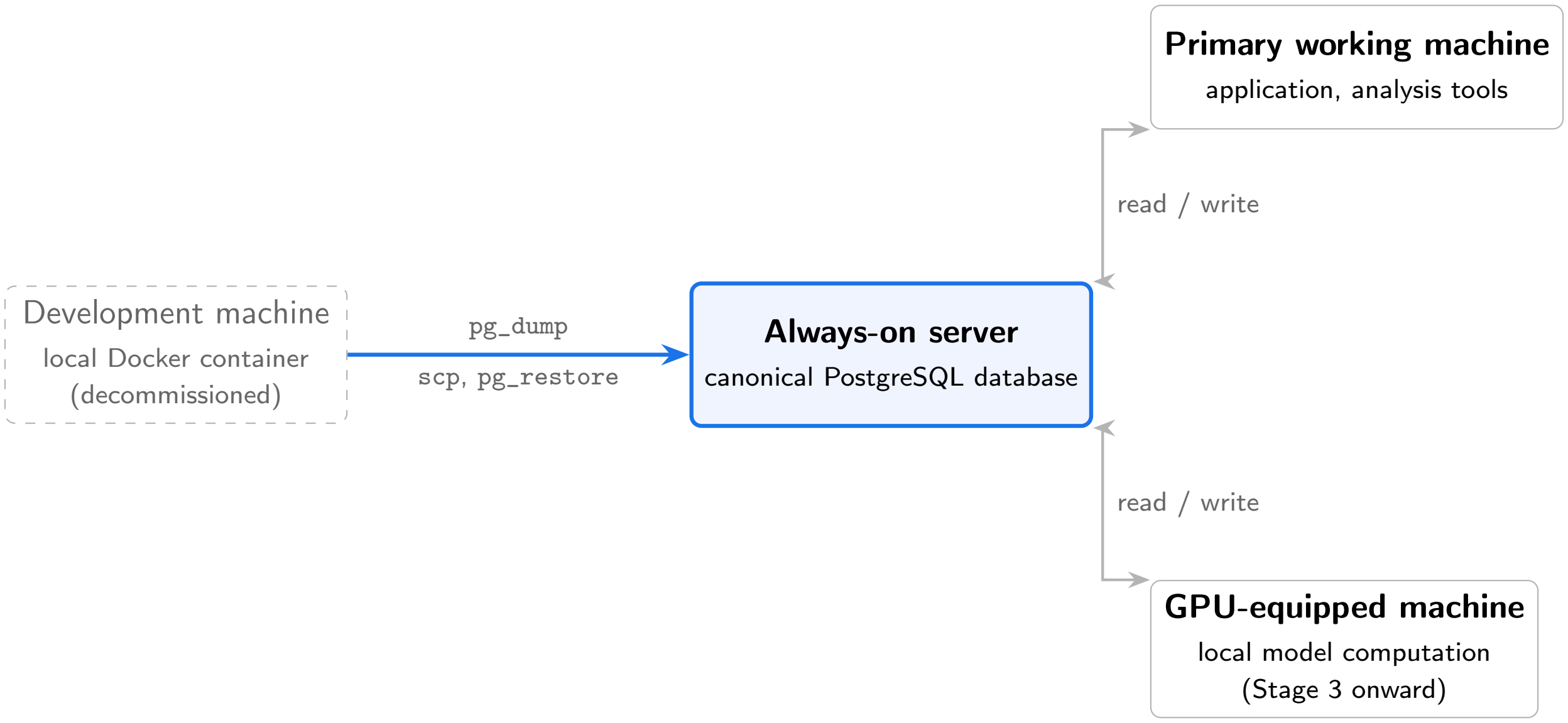

The project's database was subsequently migrated from a development machine's local
Docker container to a dedicated, always-on home server, via a standard
\texttt{pg\_dump}/\texttt{scp}/\texttt{pg\_restore} sequence. The migration was
verified at the row level --- fifty samples, thirty composition records, one hundred
seventy XRD peaks, ninety-two characterization records, and four synthesis records,
across the sixteen tables then present, with zero discrepancy against the source --- and confirmed live
by writing a new sample to the migrated database from a client machine before the
original local database was decommissioned. This completed a three-machine
architecture (a primary working machine, a GPU-equipped machine for the
computation-heavy work of the later stages, such as local language models and model
training, and the always-on server as the single canonical database), with a
small accompanying utility (\texttt{path\_repair.py}) built in response to a real
incident where a folder rename broke stored file-path references, scanning all
path-bearing columns and offering reporting, automatic, and interactive repair modes.

\section{Discussion and Limitations}

Each pipeline in \S\S4--6 was checked against something outside itself rather than
only against its own output. Each check, however, covers a particular part of its
pipeline, and the limits of that coverage are the main limitations of this work.

\paragraph{What the external checks cover.}
The XRD check on SRM~660b exercises peak finding, peak fitting and the $d$-spacing and
lattice-parameter chain at a known, monochromatic wavelength. It does not exercise the
parts specific to the laboratory diffractometer, the K$\alpha_1$/K$\alpha_2$ wavelength
table and the Rachinger stripping, which a synchrotron pattern does not need; a
reference powder measured on the laboratory's own Cu-anode instrument would close that
gap. Since the synchrotron wavelength is itself usually calibrated against a reference
powder, the check is also not an independent test of absolute accuracy (\S4.2). For
VSM, the three levels of \S5.2 check different things --- consistency between two
independently measured samples, agreement with an earlier implementation of the same
published protocol, and the numerical exactness of the shearing correction --- but no
stored quantity has yet been compared with an independent measurement of the same
specimen, such as a closed-circuit hysteresisgraph value. For SEM, the phase-fraction
tool was validated by construction, and the grain detection by whether it succeeded or
correctly flagged failure on sixteen images; grain sizes were not compared with an
independent count of the same images.

\paragraph{Stored values that need attention.}
Three groups of values already in the database should not be used downstream as they
stand.
\begin{itemize}
  \item \textbf{$BH_{\max}$ (\S5.2).} The Prozorov--Kogan demagnetizing factor used for
    the reported figures is formally derived for diamagnetic samples; for this
    project's sample geometry it differs from the more general Aharoni factor (0.394
    vs.\ 0.330), although the resulting $BH_{\max}$ differs by less than one percent.
    The field axis was checked only for the sample behind the reported
    332.6~kJ/m$^3$ and has not been re-confirmed for every other measured sample, and
    a direct cross-check of the final unit conversion against a trusted reference
    $BH_{\max}$ remains outstanding. Until these are resolved, reported $BH_{\max}$
    values should be read as provisional.
  \item \textbf{Remanence (\S5.2, \S5.3).} Stored $M_r$ values are apparent remanence,
    read at zero applied field --- for HD336, 1.2\% below the intrinsic value. For
    comparison with closed-circuit permanent-magnet data, the intrinsic remanence
    should be read at zero internal field on the same loop, which requires each
    sample's density and dimensions. The temperature coefficient
    $\alpha(M_r)$ is a normalized slope and is affected only through the temperature
    dependence of the recoil susceptibility; this is expected to be small but has not
    been checked.
  \item \textbf{XRD quick-look lattice parameters (\S4.1).} Any
    \texttt{lattice\_parameter\_a} value stored before the October~2026 correction
    reflects the old, incorrect reference table and formula and should be
    recalculated or removed.
\end{itemize}

\paragraph{Scale and generality.}
At the time of the migration the database held fifty samples, thirty composition
records and four synthesis records (\S7.3). The schema is built for fixed-width feature
extraction, but that readiness is a property of the design: a dataset large enough to
train a model has not yet been collected, and the first real use of the feature tables
will show whether the chosen columns are the right ones. The file handling covers the
instruments, software versions and naming habits found in this laboratory and in one
test batch from another operator (\S5.3); files from other sources will need the same
kind of checks. The engineering lessons come from a single project. They are reported
with the evidence for each, as observations, not as a systematic study of failure
modes in research software.

\paragraph{Human judgment in the loop.}
Keeping the operator in the loop --- SEM thresholds, per-peak and per-segment
acceptance --- was a deliberate choice wherever automation was shown to fail on real
data. Its benefit is that no automatic result is stored unreviewed. Its cost is
throughput, and agreement between operators: the stored settings make every value
traceable to the procedure that produced it, but they do not make two operators'
choices agree, and that variability has not been measured.

\section{Conclusion and Future Work}

Stage~2 established, for each of the laboratory's three primary characterization
techniques, a pipeline that is independently validated against an external ground
truth rather than only internally self-consistent, integrated into a shared database
schema designed jointly for day-to-day record-keeping and for eventual
machine-learning feature extraction, and made usable through interactive tools that
keep a human operator in the loop wherever automated judgment was shown, on real data,
to be unreliable. The resulting database --- seventeen tables, spanning composition,
synthesis routing, and three independently validated measurement modalities, now
hosted on dedicated infrastructure shared across the project's working machines ---
is the data layer on which the later stages build.

The immediate next steps for Stage~2 itself are the open items of \S8: the intrinsic
remanence, the demagnetizing-factor and field-axis checks behind $BH_{\max}$, and a
reference measurement on the laboratory's own diffractometer. Stage~3 (reported
separately) builds advisory tools on this data layer, starting with a CALPHAD-based
phase-stability advisor. Machine-learning models trained on the fixed-width feature
tables are left to later work, as is recording each recommendation together with the
measured outcome of the sample made from it, so that suggestion and measurement are
linked in the same database.

\end{document}